\documentclass[11pt,a4paper]{article}

\usepackage[utf8]{inputenc}
\usepackage[T1]{fontenc}
\usepackage[margin=2.5cm]{geometry}
\usepackage[numbers,square,sort&compress]{natbib}
\usepackage{xcolor}
\usepackage{graphicx}
\usepackage{dcolumn}
\usepackage{bm}
\usepackage{comment}
\usepackage{appendix}
\usepackage{amsmath,amssymb,amsthm}
\usepackage{tikz}
\usepackage{subcaption}
\usepackage{booktabs}
\usepackage{authblk}
\usepackage[colorlinks=true,linkcolor=blue,citecolor=blue,urlcolor=blue]{hyperref}

\newtheorem{proposition}{Proposition}
\theoremstyle{remark}
\newtheorem{remark}{Remark}

\newcommand{\bw}{\overline{w}}

\newcommand{\sgn}[1]{\mathrm{sign}\left(#1\right)}
\newcommand{\abs}[1]{\left|#1\right|}

\newlength{\tblwidth}
\newenvironment{keywords}{\par\noindent\textbf{Keywords:}\ }{\par}
\newcommand{\sep}{; }

\title{Kerr-modified three-wave resonant interactions: gain plateaus,
explosive--modulational transitions and stabilization}

\author{Marzia Romano\thanks{E-mail: \href{mailto:marzia.romano@unitus.it}{marzia.romano@unitus.it};
ORCID: \href{https://orcid.org/0009-0000-0422-152X}{0009-0000-0422-152X}}}
\affil{Dipartimento di Economia, Ingegneria, Societ\`a e Impresa,
Universit\`a della Tuscia, Via del Paradiso 47, Viterbo, Italy}
\date{}

\begin{document}

\maketitle

\begin{abstract}
We derive a Hamiltonian formulation of the three-wave resonant interaction equations with self-Kerr nonlinearity, encompassing all interaction types. Within this framework, we track the evolution of the instability gains as the Kerr terms are turned on and varied progressively. This approach reveals  previously unreported Kerr-induced instability mechanisms. Specifically, by varying the physical parameters and the intensity of the Kerr terms, we demonstrate that the introduction of Kerr nonlinearity can induce a transition between explosive and modulation instability, or trigger  an unconventional instability that affects perturbations with arbitrarily large wavenumbers without any cutoff. In the latter case, the gain approaches a finite value, which we refer to as a gain plateau. Moreover, unlike the pure three-wave resonant interaction model, which is linearly unstable for any generic choice of the physical parameters, the Kerr nonlinearity can linearly stabilize the system. 
\end{abstract}


\maketitle

\section{Introduction}\label{Intro}
Modulation instability (MI) is classically attributed to the interplay between Kerr (cubic) nonlinearity and dispersion \cite{Agrawal,ZakharovOstrovsky2009,BenjaminFeir1967}. In multi-wave systems, or in the presence of higher-order nonlinear effects, MI can occur in two distinct forms, commonly referred to as baseband and passband \cite{Baronio2015}. Although MI typically requires dispersion, it can also arise in the standard three-wave resonant interaction ($3$WRI) model despite the absence of both wave dispersion and Kerr nonlinearity \cite{Romano2,Baronio2013}. Baseband and passband MI are both characterized by a gain that vanishes at zero wavenumber of the perturbation. Conversely, it was recently shown that, for perturbations of a plane-wave background in the $3$WRI model, a non-vanishing gain at zero wavenumber implies explosive instability and finite-time nonlinear blow-up of all three waves \cite{Romano2,Romano1}. In all these cases (baseband, passband, and explosive), the gain is confined to a bounded range of perturbation wavenumbers. MI is thus a band-limited phenomenon: the gain has a finite cutoff wavenumber, beyond which perturbations cannot grow \cite{Baronio}. Here, we show that including self-Kerr nonlinearity in the $3$WRI model removes this high-wavenumber cutoff for suitable values of the Kerr coefficients, giving rise to a gain plateau, i.e., a gain that remains finite and nonzero as the perturbation wavenumber tends to infinity. From the standpoint of applications, the conditions for the existence of a gain plateau in the dispersionless regime may be relevant for triggering and controlling the onset of frequency combs in $\chi^{(2)}$ resonators \cite{Ricciardi2015,Leo2016}, as well as for the formation of supercontinuum seed structures \cite{BaronioOE}.

Moreover, in dispersive media a Kerr nonlinearity typically drives linear instability, and stabilization occurs only at later stages of propagation, when nonlinear saturation sets in \cite{Trillo,Bessin}. Standard mechanisms for achieving linear stability from the outset generally rely on dispersion to suppress the growth of perturbations \cite{Kipp,Isoard}. Moreover, it has been recently shown that, without Kerr terms, the plane-wave background of the $3$WRI system is linearly unstable for any choice of the physical parameters \cite{Romano2,Romano1}. Remarkably, we observe instead that the combination of quadratic interactions and self-Kerr terms yields linear stability at all perturbation wavenumbers, even in the absence of dispersion, but for suitable values of the Kerr coefficients.
Achieving such stability within the $3$WRI system through self-Kerr tuning may be relevant for signal control and optical processing: by suppressing the gain, this dispersionless stabilization prevents noise amplification during switching between stationary states \cite{Trillo1991}.

 In the absence of dispersion, by contrast, a Kerr-type nonlinearity alone, i.e., self- and cross-phase modulation, cannot drive a linear instability~\cite{Agrawal,Agrawal1987,Agrawal1989}. Here, we show that, when combined with the quadratic three-wave coupling, a Kerr nonlinearity can turn explosive instability into baseband or passband MI, and vise versa, even in the absence of dispersion, with or without gain plateaus.
The ability to predict and control these transitions may be of key importance in fluids and plasmas, where, within the $3$WRI model, explosive instabilities lead to finite-time blow-up \cite{Segur}. To this end, we derive analytical conditions for the transition from explosive instability to MI. Under these conditions, early-stage perturbations are expected to evolve into regular, non-divergent wave trains in the passband case, or into localized nonlinear waves, such as rogue waves, in the baseband case \cite{Baronio2015}. This provides a new route for preventing explosive growth in the nonlinear stage.

To obtain all the results described above, we first derive a unified Hamiltonian formulation of the Kerr-modified $3$WRI equations, on which our linear stability analysis is based. Within the general Hamiltonian theory of weakly nonlinear waves, three-wave interactions of decay and explosive types, as well as four-wave processes, are described by distinct interaction Hamiltonians, written in terms of canonical variables in Fourier space \cite{ZLF,ZK}. We provide an explicit realization of this framework for this system, writing the Hamiltonian directly in terms of the generalized coordinates and their conjugate momenta within a single formulation that covers all types of three-wave interaction. 

The paper is organized as follows. In Section \ref{sec:2}, we present the Hamiltonian of the $3$WRI system with Kerr nonlinearities. The generalized coordinates and their conjugate momenta are expressed in terms of the solutions of the model, and a single formulation covers all types of three-wave interaction. Perturbing a generic solution with small localized perturbations yields the linearized Hamiltonian and, from it, the linearized equations in matrix form, which hold for generic solutions and generic localized perturbations. In Section~\ref{sec:3}, we specialize this formalism to a plane-wave background perturbed by small-amplitude plane waves. From these equations, we derive the characteristic polynomial, whose roots give the dispersion relation of the perturbations and hence the associated gain functions, expressed in terms of the Kerr coefficients and the other physical parameters. We also discuss the conditions for the onset of gain plateaus, transitions between explosive instability and MI, and linear stabilization, as the system parameters are varied, and illustrate all the main cases with representative gain functions. Finally, in Section \ref{sec:4}, we summarize the main results and outline possible directions for future research.

\section{Hamiltonian
formulation and linearized equation}\label{sec:2}
In this section, we introduce what is, to our knowledge, the first Hamiltonian formulation of the $3$WRI system with self-Kerr nonlinearity encompassing all types of three-wave interactions, expressed in terms of generalized coordinates and their conjugate momenta. Then, by perturbing the generic solutions,  we derive the linearized Hamiltonian, from which the governing equations for the perturbation evolution follow in matrix form.

In the non-dispersive regime, the Kerr-modified three-wave resonant interactions are modeled by the following system
\begin{equation}
\label{3WRI}
\begin{cases}
\partial_t u_{1}+c_1 \partial_x u_{1}+i g_1 \abs{u_{1}}^2u_1=s_1c_2\,u_2^*u_3^*,\\
\partial_t u_{2}+c_2 \partial_x u_{2}+i g_2\abs{u_{2}}^2u_2=s_2c_1\, u_1^*u_3^*,\\
\partial_t u_{3}+ig_3\abs{u_{3}}^2u_3=s_3(c_1-c_2)u_1^*u_2^*\,,\\
\end{cases}
\end{equation}
where $u_j(x,t)$ are complex valued functions of space $x$ and time $t$.  The asterisk denotes their complex conjugates, the signs $s_j$ satisfy $s_j^2 = 1$ for $j = 1,2,3$, and $c_1$, $c_2$, and $c_3$ represent the propagation speeds of $u_1$, $u_2$, and $u_3$, respectively. We have chosen the reference frame where $c_3=0$. The self-interaction terms are Kerr nonlinearities, and when the Kerr coefficients $g_i$ are all zero, the system \eqref{3WRI} reduces to the one  studied in \cite{Romano2,Romano1}.\newline
The Hamiltonian of the system \eqref{3WRI} is 
\begin{equation}
H=\int_{-\infty}^{+\infty}\mathcal{H}dx,
\end{equation}
with the unified Hamiltonian density defined as 
\begin{equation}
\begin{split}\label{H}
    \mathcal{H}= &-\sigma_1\bw_1\bw_2\bw_3+\sigma_2w_1w_2w_3 -\frac{c_1}{2}w_1\partial_x \bw_1\\&+\frac{c_1}{2}\bw_1\partial_x w_1-\frac{c_2}{2} w_2\partial_x\bw_2+\frac{c_2}{2}\bw_2\partial_xw_2 \\& +\frac{i}{2}s_2s_3c_2 g_1w_1^2\bw_1^2+\frac{i}{2}s_1s_3 c_1g_2w_2^2\bw_2^2\\&+\frac{i}{2}s_1s_2(c_1-c_2)g_3w_3^2\bw_3^2,
\end{split} 
\end{equation}
where we have introduced a set of generalized coordinates
\begin{equation}\label{coor}
\begin{split}
w_1=s_2s_3\frac{u_1}{\sqrt{\abs{c_2}}}, & \quad \quad w_2=s_1s_3\frac{u_2}{\sqrt{\abs{c_1}}}, \\ w_3=&s_1s_2\frac{u_3}{\sqrt{\abs{c_1-c_2}}},
\end{split}
\end{equation}
and their associated momenta 
\begin{equation}\label{m}
\begin{split}
\bw_1=\sgn{c_2}\frac{u^*_1}{\sqrt{\abs{c_2}}},  \quad\quad &\bw_2=\sgn{c_1}\frac{u^*_2}{\sqrt{\abs{c_1}}}, \\ \bw_3=\sgn{c_1-c_2}&\frac{u^*_3}{\sqrt{\abs{c_1-c_2}}},
\end{split}
\end{equation}
whereas $\sgn{\cdot}$ denotes the sign of its argument, and we have defined the coefficients 
\begin{equation}\label{sigma1}
\sigma_1=s_1s_2s_3\sgn{c_1c_2(c_1-c_2)}\sqrt{\abs{c_1c_2(c_1-c_2)}},
\end{equation}
 \begin{equation}\label{sigma2}
\sigma_2=s_1s_2s_3\sqrt{\abs{c_1c_2(c_1-c_2)}}.
  \end{equation}
Accordingly, the system \eqref{3WRI} can also be written in Hamiltonian form
\begin{equation}\label{3WRI:H}
\begin{cases}
\partial_t w_j=-\frac{\delta H}{\delta \bw_j} ,\\ 
\partial_t \bw_j=\frac{\delta H}{\delta w_j} , \qquad\qquad j=1,2,3,
\end{cases}
\end{equation}
that is,
\begin{equation}\label{eq:H}
\partial_t W= \mathcal{J} \nabla_w H.
\end{equation}
where $\mathcal{J}$ is a $6\times 6$ symplectic matrix defined as \footnote{We denote by $\mathbf{I}_{m\times n}$ the identity matrix $m\times n$.} 
\begin{equation}\label{J}
\mathcal{J}=
\begin{pmatrix}
0 &\mathbf{I}_{3\times3}\\
-\mathbf{I}_{3\times3}&0
\end{pmatrix}.
\end{equation}
The diagonal matrix solution is
\begin{equation}\label{w:vec}
W=\operatorname{diag}\bigl(\bw_1,\ \bw_2,\ \bw_3,\ w_1,\ w_2,\ w_3\bigr),
\end{equation}
and $\nabla_w H$ is the functional gradient of \eqref{H} expressed as 
\begin{equation}
\nabla_w H=\operatorname{diag}\Biggl(\frac{\delta H}{\delta \bw_1},\frac{\delta H}{\delta \bw_2},\frac{\delta H}{\delta \bw_3},\frac{\delta H}{\delta w_1},\frac{\delta H}{\delta w_2},\frac{\delta H}{\delta w_3}\Biggl),
\end{equation}
with non-vanishing entries along the diagonal given by 
\begin{equation}\label{der1:a}
\frac{\delta H}{\delta \bw_j}=\frac{\partial \mathcal{H}}{\partial \bw_j}-\partial_x\frac{\partial \mathcal{H}}{\partial (\partial_x\bw_j)},
\end{equation} 
\begin{equation}\label{der1:b}
\frac{\delta H}{\delta w_j}=\frac{\partial \mathcal{H}}{\partial w_j}-\partial_x\frac{\partial \mathcal{H}}{\partial (\partial_x w_j)},
\end{equation}
for $j=1,2,3$.\newline
In order to obtain the linearized equation within this formal framework, we perturb the solutions $w_j$ with small localized perturbations $dw_j$, that is   $|dw_j|<<1$ and $|dw_j|\rightarrow 0$ as $x\rightarrow\pm\infty$, so that
\begin{equation}\label{eq:w}
w_j(1+d w_j), \qquad \bw_j(1+d \bw_j), \qquad j=1,2,3.
\end{equation}
Consequently, the Hamiltonian at second order in the perturbations takes the expression
\begin{equation}\label{pert:H}
\begin{split}
H_{\delta}&=\int_{-\infty}^{+\infty}\left\{\mathcal{H}+ \mathbf{I}_{1\times 6}\cdot \left[\left(\nabla_w H\right) W d W\right] \cdot \mathbf{I}_{6\times 1}+\right. \\&  \left.\frac{1}{2} (\mathbf{I}_{1\times 6}\cdot W d W )Hess\left[H\right](W d W \cdot \mathbf{I}_{6\times 1}) \right\}dx,
\end{split}
\end{equation}
where \begin{equation}\label{vec}
dW=\operatorname{diag}\bigl(
d \bw_1, d \bw_2, d \bw_3, d w_1, d w_2,d w_3\bigr),
\end{equation}
represents the matrix perturbation, and $Hess[H]$ denotes the functional Hessian matrix of \eqref{H}, that is, the matrix of second functional derivatives of $H$ with respect to $\bw_j$ and $w_j$.  Finally, the linearized equation reads
\begin{equation}\label{lin}
\partial_t \left(dW \mathbf{I}_{6\times 1}\right)= W^{-1}\left[\mathcal{J} Hess\left[\mathcal{H}\right] W-(\partial_t W)\right] \left( dW \mathbf{I}_{6\times 1}\right),
\end{equation}
that is, the evolution equation for the perturbation $dW$.

\section{Linear instabilities and stabilization induced by self-Kerr nonlinearity}\label{sec:3}

In the following, we specialize the linearized equation \eqref{lin} to a plane wave background perturbed by small-amplitude plane waves. Setting the determinant of the resulting linear system to zero yields the dispersion relation of the perturbations and hence the associated gains as functions of the Kerr coefficients and other physical parameters. From the gain, we then derive analytical conditions for the onset of gain plateaus, for transitions between explosive instability and MI, and for linear stabilization, and we illustrate each regime with representative gain functions.

In particular, the plane-wave solutions we consider are
\begin{equation}\label{plane}
u_j = a_j\, e^{i(\eta_j t - \nu_j x)}, \quad j = 1,2, \qquad
u_3 = i\, a_3\, e^{i(\eta_3 t - \nu_3 x)},
\end{equation}
with real amplitudes $a_1$, $a_2$, $a_3$, where
\begin{equation}\label{a3}
a_3 = s_3\, a_1 a_2\, \frac{c_1 - c_2}{\eta_1 + \eta_2},
\end{equation}
and with frequencies and wavenumbers satisfying the resonance conditions
\begin{equation}\label{resonant}
\eta_1 + \eta_2 + \eta_3 = 0, \qquad \nu_1 + \nu_2 + \nu_3 = 0.
\end{equation}
We then perturb the plane waves \eqref{plane} by adding small-amplitude plane-wave perturbations $d\alpha_j(x,t)$ to the amplitudes $a_j$, and, analogously, perturbations $d\tilde{\alpha}_j(x,t)$ to the amplitudes of the complex conjugates $u_j^*$, which are treated as independent. According to \eqref{eq:w}, this induces the perturbations $dw_j$ and $d\bw_j$ of the generalized coordinates \eqref{coor} and of their conjugate momenta \eqref{m}, so that \eqref{vec} takes the form
\begin{equation}\label{vec:bis}
 d W=\operatorname{diag}\Biggl(
    \frac{d \tilde{\alpha}_1}{a_1},\frac{d \tilde{\alpha}_2}{a_2},\frac{d \tilde{\alpha}_3}{a_3},\frac{d \alpha_1}{a_1},\frac{d \alpha_2}{a_2},\frac{d \alpha_3}{a_3}\Biggr),
\end{equation}
where
\begin{equation}
\begin{split}
d \alpha_j(x,t)=b_j^*(t) e^{-i Q x}+b_j(t) e^{i Q x},\\
d \tilde{\alpha}_j(x,t)=\tilde{b}_j^*(t) e^{i Q x}+\tilde{b}_j(t) e^{-i Q x},
\end{split}
\end{equation}
for $j=1,2,3$, so that $|d \alpha_j|,|d \tilde{\alpha}_j|<<1$ implies $|b_j|, |\tilde{b}_j|<<1$.\newline
Thus, collecting all the terms multiplied by $e^{iQ x}$,  the linearized equation \eqref{lin} becomes (Appendix \ref{app:lin}) 
\begin{equation}\label{lin2}
\partial_t \left(B(t)\mathbf{I}_{6\times 1}\right)= i\, \Theta\left(B(t)\mathbf{I}_{6\times 1}\right),
\end{equation}
and the perturbation is the diagonal matrix
\begin{equation}\label{B}
    B(t)=\operatorname{diag}\bigl(
\tilde{b}^*_1(t), \tilde{b}^*_2(t), \tilde{b}^*_3(t), b_1(t), b_2(t), b_3(t)\bigr),
\end{equation}
whereas the matrix $\Theta$ has the following non-vanishing entries
\begin{equation*}\label{W:mat}
\begin{split}
&\Theta_{11}=-c_1 Q-s_1 c_2 \frac{a_2 a_3}{a_1}+g_1a_1, \quad \Theta_{14}=g_1a_1,\\ &\Theta_{15}=s_1c_2a_3, \quad \Theta_{16}=s_1c_2a_2,\\
& \Theta_{22}=-c_2 Q-s_2 c_1 \frac{a_1 a_3}{a_2}+g_2a_2,\quad \Theta_{24}=s_2c_1a_3,\\
& \Theta_{25}=g_2a_2,\quad \Theta_{26}=s_2c_1a_1,\\
& \Theta_{33}=-2+g_3a_3,\quad \Theta_{34}=s_3(c_1-c_2)a_2\\
&\Theta_{35}=s_3(c_1-c_2)a_1,\quad \Theta_{36}=g_3a_3\\
& \Theta_{41}=-g_1a_1,\quad \Theta_{42}=-s_1c_2a_3\\
&\Theta_{43}=-s_1c_2a_2, \quad \Theta_{44}=-c_1Q+s_1c_2\frac{a_2a_3}{a_1}-g_1a_1,\\
&\Theta_{51}=-s_2c_1a_3, \quad \Theta_{52}=-g_2a_2\\
&\Theta_{53}=-s_2c_1a_1, \quad \Theta_{55}=-c_2Q+s_2c_1\frac{a_1a_3}{a_2}-g_2a_2,\\
& \Theta_{61}=-s_3(c_1-c_2)a_2, \quad \Theta_{62}=-s_3(c_1-c_2)a_1,\\
&\Theta_{63}=-g_3a_3, \quad\Theta_{66}=2-g_3a_3.
\end{split}
\end{equation*}
Solving \eqref{lin2} is equivalent to finding the $\Omega$-roots of the characteristic polynomial  associated with the matrix $\Theta$. 
Introducing the quantities
\begin{align}\small
  \Delta_0 &= 2 -a_1 a_2(c_1-c_2)g_3s_3 , \label{eq:D0}\\
  \Delta_1 &= \left[\tfrac14 a_2^4 c_2^2 (c_1-c_2)^2 - s_1 s_3g_1a_1 a_2^2c_2(c_1-c_2) \right],
             \label{eq:D1}\\
  \Delta_2 &= \left[\tfrac14 a_1^4 c_1^2 (c_1-c_2)^2 - s_2 s_3g_2 a_2a_1^2c_1(c_1-c_2) \right],
             \label{eq:D2}
\end{align}
this characteristic polynomial can be written as
\begin{equation}
\begin{split}
  &P(\Omega,Q) = \Omega^2(\Omega+c_1Q)^2(\Omega+c_2Q)^2 \\
  &\;- 2\Delta_0\,(\Omega+c_1Q)^2(\Omega+c_2Q)^2 \\
  &\;- \Delta_1\,\Omega^2(\Omega+c_2Q)^2
     - \Delta_2\,\Omega^2(\Omega+c_1Q)^2 \\
  &\;+ \tfrac12\,s_1s_2\,a_1^2a_2^2c_1c_2(c_1-c_2)^2 \\
  &\qquad\times\Omega^2(\Omega+c_1Q)(\Omega+c_2Q) \\
  &\;+ 2s_3(c_1-c_2)\,\Omega(\Omega+c_1Q)(\Omega+c_2Q) \\
  &\qquad\times\bigl[s_1a_2^2c_2(\Omega+c_2Q)
                   + s_2a_1^2c_1(\Omega+c_1Q)\bigr] .
\end{split}
\label{PW:eq}
\end{equation}
When all the coefficients $g_j$ vanish, \eqref{PW:eq} reduces to the characteristic polynomial for the pure $3$WRI model \cite{Romano2}.\newline
The $\Omega$-roots of $P(\Omega,Q)$ provide the dispersion relations for the perturbations; that is, for $j=1,2,3$, the frequencies $\Omega_j$ of the perturbations $dw_j$ and $d\bw_j$ as functions of their wavenumber $Q$, the Kerr coefficients $g_j$, and the other physical parameters.
If the imaginary part of a frequency $\Omega_j$ of the perturbations, that is, the gain function $\Gamma_j(Q)=\abs{Im \left(\Omega_j(Q)\right)}$, is non-zero for some values of $Q$, then the system is linearly unstable. Nevertheless, besides the linear stability, the passband and the baseband MI  are characterized by $\Gamma_j(0)=0$; instead, the explosive instability of the $3$WRI system is identified unambiguously by $\Gamma_j(0)\ne0$ \cite{Romano1}. Therefore, in order to distinguish the explosive case from the modulational or stable ones, we specialize the characteristic polynomial in the case when $Q=0$, that is,
\begin{equation}\label{PW:g}
P\left(\Omega,0\right)=\Omega^6+\mathcal{R}(0;g)\Omega^4, 
\end{equation}
where 
\begin{equation}
\begin{split}
\mathcal{R}(0;g)=\mathcal{R}_{3WRI}+\mathcal{R}_g,
\end{split}
\end{equation}
and
\begin{equation}
\begin{split}
  \mathcal{R}_{3WRI}=&-4-\frac{1}{4}(c_1-c_2)^2\left(a_1^2c_1s_2-a_2^2c_2s_1\right)^2\\&+2 (c_1-c_2)s_3\left(s_1c_2a_2^2+s_2c_1a_1^2\right),
\end{split}
\end{equation}
\begin{equation}
\begin{split}
  \mathcal{R}_{g}=  s_3a_1a_2(c_1-c_2)\left(2g_3+s_1g_1c_2a_2+s_2g_2c_1a_1\right).
\end{split}
\end{equation}
In order to observe a non-zero gain function at $Q=0$, the two non-zero $\Omega$-roots take the expressions
\begin{equation}\label{gain1}
\Omega_j=\sqrt{-\mathcal{R}(0;g)}\ne0,
\end{equation}
with the condition
\begin{equation}\label{cond:2}
    \mathcal{R}(0;g)>0,
\end{equation}
that is,
\begin{equation}\label{cond:2bis}
    \mathcal{R}_{3WRI}+\mathcal{R}_{g}>0,
\end{equation}
which reduces to the condition $\mathcal{R}_{3WRI}>0$ of having explosive instability and then explosive solutions at the nonlinear stage in the $3$WRI system without the Kerr effect. Trivially, we observe that $\Gamma(0)=0$ when
\begin{equation}\label{cond0}
\mathcal{R}_{3WRI}+\mathcal{R}_{g}\le0.
\end{equation}

\begin{table}
\caption{All possible combinations of signs of the functions $\mathcal{R}_{3WRI}$ and $\mathcal{R}_{g}$ that provide the condition $\mathcal{R}_{3WRI}+\mathcal{R}_{g}\le0$, i.e.,  $\Gamma_j(0)=0$.}\label{tbl1}
\begin{tabular*}{\tblwidth}{@{}ll@{}}
\toprule
 $\mathcal{R}_{3WRI}\ne-\mathcal{R}_{g}$\\
\midrule
 Case A. \quad\quad\quad $\mathcal{R}_{3WRI}<0$, $\mathcal{R}_{g}<0$ \\ 
\midrule
 Case B. \quad\quad\quad $\mathcal{R}_{3WRI}<0$, $\mathcal{R}_{g}>0$ \\ 
 \midrule
  Case C. \quad\quad\quad $\mathcal{R}_{3WRI}>0$, $\mathcal{R}_{g}<0$ \\ 
  \midrule 
   $\mathcal{R}_{3WRI}=-\mathcal{R}_{g}$\\
  \midrule
    Case D.  \quad\quad\quad $\mathcal{R}_{3WRI}>0$, $\mathcal{R}_{g}<0$\\
    \midrule
    Case E. \quad\quad\quad $\mathcal{R}_{3WRI}<0$, $\mathcal{R}_{g}>0$\\ 
\bottomrule
\end{tabular*}
\end{table}

\begin{table}
\caption{All possible combinations of signs of the functions $\mathcal{R}_{3WRI}$ and $\mathcal{R}_{g}$ that provide the condition $\mathcal{R}_{3WRI}+\mathcal{R}_{g}>0$, i.e.,  $\Gamma_j(0)\ne0$.}\label{tbl2}
\begin{tabular*}{\tblwidth}{@{}ll@{}}
\toprule
 Case 1. \quad\quad\quad $\mathcal{R}_{3WRI}>0$, $\mathcal{R}_{g}>0$ \\ 
\midrule
  Case 2. \quad\quad\quad $\mathcal{R}_{3WRI}>0$, $\mathcal{R}_{g}<0$ \\ 
   \midrule
 Case 3. \quad\quad\quad $\mathcal{R}_{3WRI}<0$, $\mathcal{R}_{g}>0$ \\ 
\bottomrule
\end{tabular*}
\end{table}
\begin{remark}
    Both conditions~\eqref{cond:2bis} and~\eqref{cond0} are unaffected by the introduction of spatial-derivative terms in~\eqref{3WRI}, such as dissipation or dispersion of any order. Indeed, these conditions are evaluated at $Q=0$, where every term coming from spatial derivatives vanishes.
    \end{remark}
Although the stability at $Q=0$ is governed solely by the sign of $\mathcal{R}_{3WRI}+\mathcal{R}_{g}$, classifying the cases by the signs of the two functions separately is meaningful because $\mathcal{R}_{3WRI}$ is independent of the coupling coefficients $g_j$ and thus describes the pure three-wave resonant interaction, while $\mathcal{R}_{g}$ contains the entire linear dependence on the $g_j$. All cases are reported in Table \ref{tbl1} and Table \ref{tbl2} when $\mathcal{R}_{3WRI}+\mathcal{R}_g\le0$ and $\mathcal{R}_{3WRI}+\mathcal{R}_g>0$, respectively. \newline
In the paragraphs that follow, we derive the conditions required for gain plateaus at large $\abs{Q}$ and for observing transitions between explosive and MI.
\subsection{Gain plateaus at large $|Q|$ and stabilization}
In what follows, we show that the $3$WRI system with Kerr nonlinearities can be linearly unstable in the limit $|Q|\to\infty$, and we derive the threshold conditions for the existence of gain plateaus, regardless of whether they arise as the high-wavenumber extension of an explosive instability or MI.\newline
In all the cases of Tables~\ref{tbl1} and \ref{tbl2}, the Kerr nonlinearity can give rise to gain functions that, to the best of our knowledge, have not been reported before. Indeed, all the linear instabilities described in the literature involve perturbations whose wavenumbers lie within a finite band of $Q$; see, for instance, \cite{Romano2,Romano1,Degasperis2018,CasoHuerta2021}. In contrast, below we show that there exist baseband, passband, and explosive instabilities whose gains extend to arbitrarily large wavenumbers $\abs{Q}$ without any cut-off. \newline

We rewrite the characteristic polynomial as follows
\begin{equation}\label{eq:disp}
  P(\Omega,Q) = \sum_{n=0}^{6} k_n(Q)\,\Omega^n,
  \qquad k_6 = 1 .
\end{equation}
For $|Q|\to\infty$, we have $\Omega \sim  \lambda Q$ (Appendix \ref{sec:0}) with  $\lambda=O(1)$. At the leading 
order $Q^6$ in \eqref{PW:eq} and neglecting all the other terms $O(Q^n)$ with $n\le5$, the vanishing of the characteristic polynomial  gives
\begin{equation}
  \lambda^2\,(\lambda + c_1)^2\,(\lambda + c_2)^2 = 0 .
  \label{eq:leading}
\end{equation}
The six $\Omega$-roots of \eqref{eq:disp} therefore split into three pairs associated with the double
roots $\lambda = 0$, $\lambda = -c_1$, and $\lambda = -c_2$. We assume
\begin{equation}  \label{eq:ansatz}
\begin{split}
  &\Omega_j = -\,c_j\,Q+\epsilon_j, \qquad j = 1,2,\\&\Omega_0=\epsilon_0,
  \end{split}
\end{equation}
where $\epsilon_j$ are terms that can be neglected with respect to the main order in $Q$ (Appendix \ref{sec:0}).
Substituting \eqref{eq:ansatz} into \eqref{PW:eq}, all the coefficients multiplied by $Q^5$ and $Q^6$ vanish, while the coefficients at the next leading order , i.e., $Q^4$, read \footnote{Specifically, even the terms multiplied by $Q^n$ with $n=0,1,2,3$ vanish.}
\begin{align}
  j=0:&\quad 2 c_1^2 c_2^2\, \left(\epsilon_0^2-\Delta_0\right),\label{eq1} \\
  j=1:&\quad c_1^2 (c_1-c_2)^2\left(\epsilon_1^2-\Delta_1\right)\, , \label{eq2}\\
  j=2:&\quad c_2^2 (c_1-c_2)^2\,\left(\epsilon_2^2-\Delta_2\right).\label{eq3}
\end{align}
where $\Delta_0$, $\Delta_1$ and $\Delta_2$ are provided by \eqref{eq:D0}, \eqref{eq:D1} and \eqref{eq:D2}, respectively. Therefore, for $\abs{Q}\rightarrow\infty$, the vanishing of the characteristic polynomial at the leading order implies the vanishing of the terms \eqref{eq1}, \eqref{eq2}, or \eqref{eq3}, which yields
\begin{equation}
\epsilon_j^2=\Delta_j, \qquad j=0,1,2,
\end{equation}
and the gain functions \eqref{eq:ansatz} become
\begin{equation}
\Omega_j\sim-c_jQ\pm \sqrt{\Delta_j}, \qquad j=1,2,
\end{equation}
\begin{equation}
\Omega_0\sim\pm \sqrt{\Delta_0}.
\end{equation}
Based on the findings above, we state the following proposition about the conditions for linearly instability of the system \eqref{3WRI} as $|Q|\rightarrow\infty$.
\begin{proposition}\label{prop:1}
The system \eqref{3WRI} is linearly unstable
at large $|Q|$ if and only if at least a $\Delta_j < 0$, in which case its gain tends
to the constant value
\begin{equation}\label{eq:Gamma_j}
  \Gamma_j \equiv \lim_{|Q|\to\infty}
  \bigl|Im\left(\Omega_j(Q)\right)\bigr| =  \bigl|\sqrt{\Delta_j} \bigr|,
\end{equation}
as $|Q|\to\infty$.\newline
The system \eqref{3WRI} is linearly stable as $\abs{Q}\rightarrow \infty$ if and only if  all the $\Delta_j\ge 0$  so that all the gains vanish.
\end{proposition}

\begin{figure*}[!t]
  \centering
  \begin{minipage}[b]{0.48\textwidth}
    \centering
    \includegraphics[width=\linewidth]{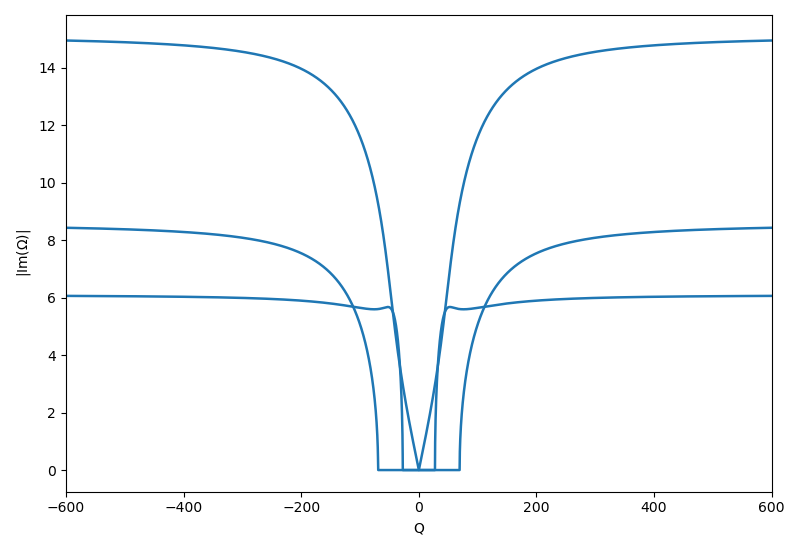}\\[-0.3\baselineskip]
    (a) $g_1=-0.93$, $g_2=1.16$, $g_3=-0.19$
  \end{minipage}\hfill
  \begin{minipage}[b]{0.48\textwidth}
    \centering
    \includegraphics[width=\linewidth]{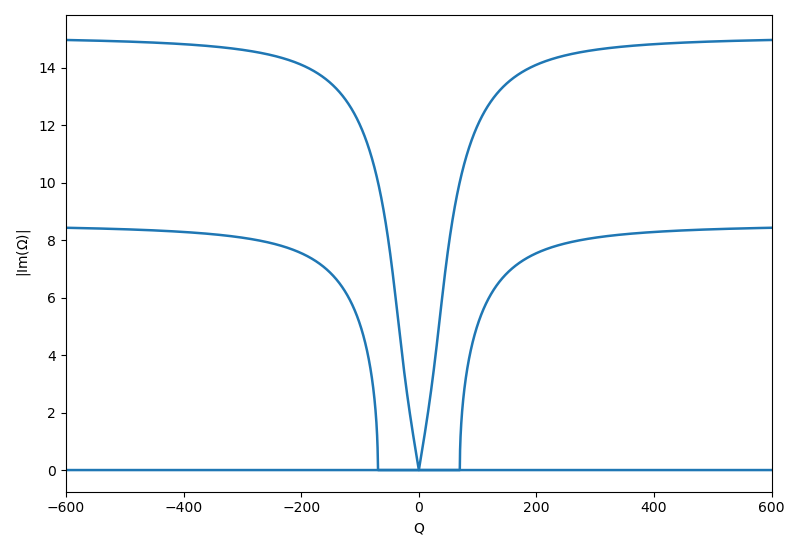}\\[-0.3\baselineskip]
    (b) $g_1=-0.93$, $g_2=1.16$, $g_3=-0.01833$
  \end{minipage}

  \vspace{0.6\baselineskip}

  \begin{minipage}[b]{0.48\textwidth}
    \centering
    \includegraphics[width=\linewidth]{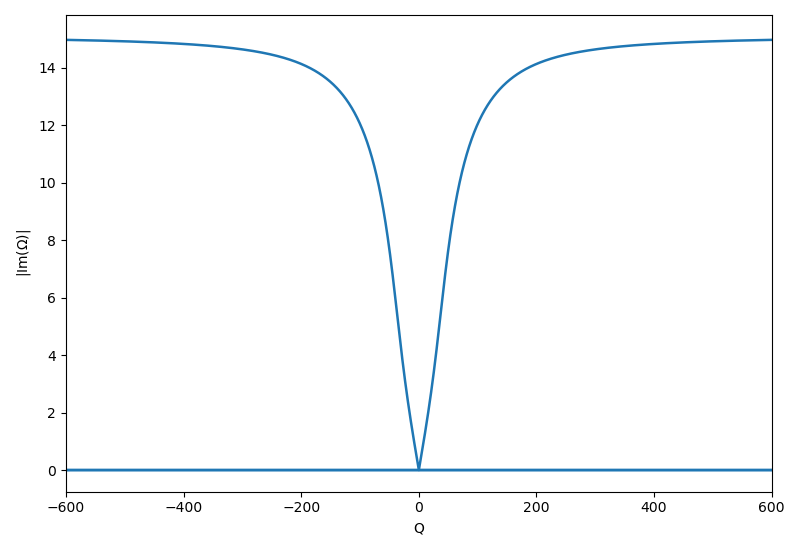}\\[-0.3\baselineskip]
    (c) $g_1=-0.93$, $g_2=0.9623$, $g_3=-0.01833$
  \end{minipage}\hfill
  \begin{minipage}[b]{0.48\textwidth}
    \centering
    \includegraphics[width=\linewidth]{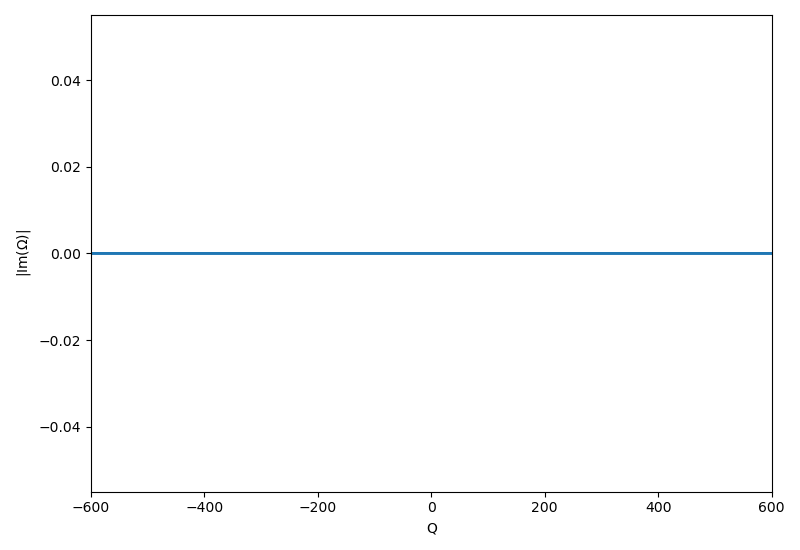}\\[-0.3\baselineskip]
    (d) $g_1=-0.66$, $g_2=0.9623$, $g_3=-0.01833$
  \end{minipage}

\caption{Gain $|\mathrm{Im}(\Omega)|$ versus $Q$ for $a_1=18$, $a_2=10$, $c_1=0.2$, $c_2=0.8$, $s_1=s_3=1$, $s_2=-1$:
  (a) one baseband plateau and two passband plateaus;
  (b) one baseband plateau and one passband plateau;
  (c) one baseband plateau;
  (d) no plateaus, the system is linearly stable.}
  \label{panel}
\end{figure*}

\begin{remark}
By \eqref{eq:Gamma_j} that involves the expressions  \eqref{eq:D0}, \eqref{eq:D1}, \eqref{eq:D2}, we observe that each plateau is dependent on a single Kerr coefficient: $\Gamma_0$ depends
only on $g_3$, $\Gamma_1$ only on $g_1$, and $\Gamma_2$ only on $g_2$. In
particular, $g_1$ and $g_2$ do not affect the plateau of the branch
$\Omega \simeq 0$, but they may generate plateaus on the branches
$\Omega \simeq -c_1 Q$ and $\Omega \simeq -c_2 Q$, respectively.
\end{remark}
Since all the $g_j$ vanish in the absence of the Kerr effect, one has
$\Delta_0 = 2$ and $\Delta_{1,2} > 0$ in that case, so that no plateau
exists: gain functions extending to arbitrarily large $|Q|$ are a purely
Kerr-induced effect. 
On the other hand, the system \eqref{3WRI} can have no plateaus as $\abs{Q}\rightarrow\infty$ even if a Kerr nonlinearity is turned on. We introduce the Kerr contributions
\begin{equation}
\begin{split}
  T_0 = 2\,a_1 a_2\,(c_1-c_2)\,g_3\,s_3 ,& \qquad 
  T_1 =s_1 s_3\,a_1 a_2^2\,c_2\,(c_1-c_2)\,g_1 , \qquad\\
  T_2 = s_2 s_3&\,a_1^2 a_2\,c_1\,(c_1-c_2)\,g_2 ,
  \label{eq:XT}
  \end{split}
\end{equation}
and the three-wave quantities
\begin{equation}
\begin{split}
A_0=2\qquad  & A_1 = \tfrac14\,a_2^4 c_2^2 (c_1-c_2)^2 , \qquad\\
  A_2 = \tfrac14\,&a_1^4 c_1^2 (c_1-c_2)^2 ,
  \end{split}
\end{equation}
so that $\Delta_0 = 2 - T_0$, $\Delta_1 = A_1 - T_1$, and $\Delta_2 = A_2 - T_2$, where $A_1$ and $A_2$ are strictly positive for any generic choice of the physical parameters.
 Proposition \ref{prop:1} can be reformulated in a more specific way.
\begin{proposition}
    Let us suppose there is at least a Kerr term, i.e., $g_j\ne0$, so that the Kerr contribution is $T_j\ne0$. The corresponding branch $\Omega_j$ has a plateau as $\abs{Q}\rightarrow\infty$ if and only if $A_j>T_j$. No plateau occurs if and only if\,\,  $T_j\le A_j$.
\end{proposition}
Therefore, if the threshold condition $A_j>T_j$ is not satisfied, the associated root $\Omega_j$ does not develop any plateau as $\abs{Q}\rightarrow0$ even if $g_j\ne0$.
Moreover, as $|Q|\to\infty$, no plateau at any branch occurs if and only if
\begin{equation}
  T_0 \le A_0 , \qquad T_1 \le A_1 , \qquad T_2 \le A_2,
  \label{eq:noplateau}
\end{equation}
that is, the system \eqref{3WRI} is linearly stable for arbitrarily large values of the wavenumber of the perturbations.
\begin{table}
\caption{Number of gain plateaus obtained by bringing the Kerr coefficients
$g_j$ below their plateau thresholds, with $a_1=18$, $a_2=10$, $c_1=0.2$,
$c_2=0.8$, $s_1=s_3=1$, $s_2=-1$, for which $\mathcal{R}_{3WRI}\simeq-1909.3$;
$N_p$ is the number of plateaus.}\label{tbl3}
\setlength{\tabcolsep}{4pt}
\begin{tabular*}{\tblwidth}{@{\extracolsep{\fill}}cccccc@{}}
\toprule
$N_p$ & $g_1$ & $g_2$ & $g_3$ & $\mathcal{R}_g$
  & $\mathcal{R}_{3WRI}+\mathcal{R}_g$ \\
\midrule
3 & $-0.93$ & $1.16$ & $-0.19$ & $1295.6$ & $-613.7$  \\
2 & $-0.93$ & $1.16$ & $-0.01833$ & $1258.5$ & $-652.6$  \\
1 & $-0.93$ & $0.9623$  & $-0.01833$ & $1181.6$ & $-753.7$  \\
0 & $-0.66$  & $0.9623$  & $-0.01833$ & $948.3$ &  $-1909.3$ \\
\bottomrule
\end{tabular*}
\end{table}
\,\newline
As shown in Table \ref{tbl3} and in Figure \ref{panel}, as the Kerr coefficient associated with a given plateau is decreased below
its threshold, the corresponding unbounded instability band does not develop
a cut-off; instead, its lower edge moves to arbitrarily large wavenumbers
while the plateau height vanishes, causing the plateau to disappear without
turning into a band-limited gain..

\begin{figure*}[t]
  \centering
  \begin{minipage}[b]{0.32\textwidth}
    \centering
    \includegraphics[width=\textwidth]{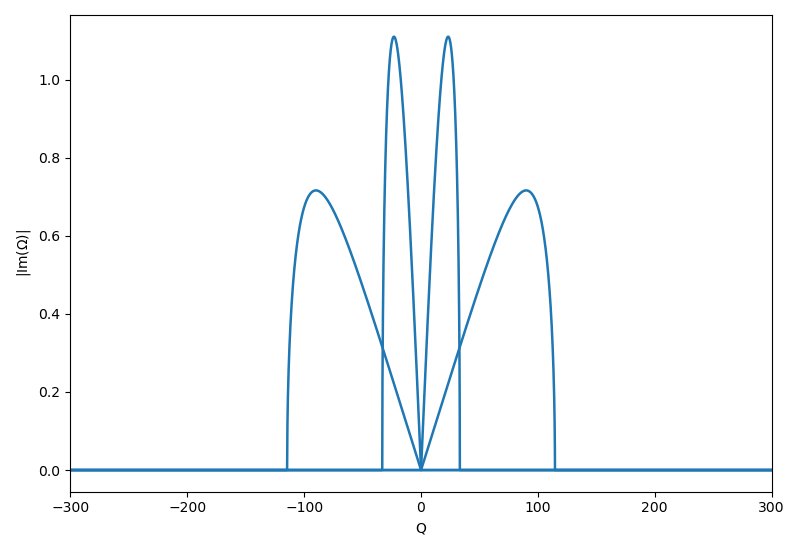}\\
    (a) $g_1=g_2=g_3=0$
  \end{minipage}
  \hfill
  \begin{minipage}[b]{0.32\textwidth}
    \centering
    \includegraphics[width=\textwidth]{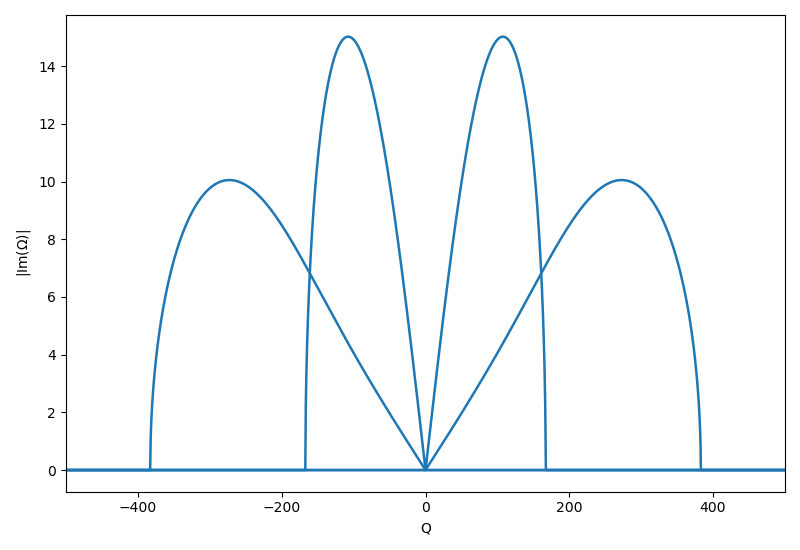}\\
    (b) $g_1=2$, $g_2=-2$, $g_3=0.5$
  \end{minipage}\label{fig:stabB}
  \hfill
  \begin{minipage}[b]{0.32\textwidth}
    \centering
    \includegraphics[width=\textwidth]{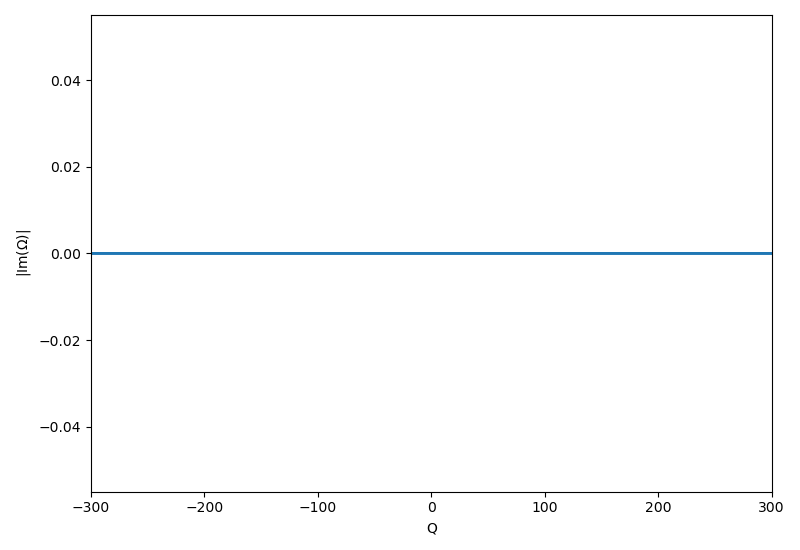}\\
    (c) $g_1=-0.6$, $g_2=0.9$, $g_3=-0.01$
  \end{minipage}
  \caption{Gain $|\mathrm{Im}(\Omega)|$ versus $Q$ for $a_1=18$, $a_2=10$,
  $c_1=0.2$, $c_2=0.8$, $s_1=s_3=1$, $s_2=-1$. (a) Pure $3$WRI model,
  $g_1=g_2=g_3=0$: two baseband instabilities. (b) Kerr coefficients below
  their plateau thresholds: the system is still linearly unstable. (c) Kerr
  coefficients below their plateau thresholds: the gain vanishes identically
  and the system is linearly stable for all wavenumbers.}
  \label{fig:stab}
\end{figure*}

We stress that the conditions $\Delta_j>0$ exclude the gain plateaus but do
not guarantee linear stability at finite wavenumbers. A Kerr coefficient $g_j$ is said to be below its threshold when
$\Delta_j>0$.
For instance, for the same physical parameters as in Figure~\ref{fig:stab}
and $g_1=2$, $g_2=-2$, $g_3=0.5$, all the Kerr coefficients are below their
thresholds, yet the system exhibits a band-limited MI
(Figure~\ref{fig:stab}, central panel). Nevertheless, stable configurations do exist: the Kerr nonlinearity can not
only remove the non-vanishing gain at zero wavenumber of the perturbations,
but also completely suppress the MIs of the resonant triad. For the same
physical parameters, the pure 3WRI model ($g_1=g_2=g_3=0$) exhibits a
band-limited MI (Figure~\ref{fig:stab}, left panel), whereas for
$g_1=-0.6$, $g_2=0.9$, $g_3=-0.01$, again all below their thresholds, the
gain vanishes identically and the system is linearly stable at all
wavenumbers (Figure~\ref{fig:stab}, right panel).  At present, no simple analytical
condition is available to discriminate between stable and unstable
configurations, and finding such conditions remains an open
problem.

To check that this stable configuration is not a
limiting case, lying on a transition curve where the physical parameters are
constrained, we perturbed it by multiplying each of the parameters $a_1$,
$a_2$, $c_1$, $c_2$, $g_1$, $g_2$, $g_3$ by an independent random factor
$1+\varepsilon r$, with $r$ uniformly distributed in $[-1,1]$ and
$\varepsilon=0.01$. In all the perturbed configurations we
considered, the gain vanishes identically; thus, the system remains
linearly stable. Hence, the stable configuration belongs to a region
of the parameter space where stable configurations also
exist around it.

\subsection*{Transitions between explosive and modulation instabilities}
\begin{figure*}[!t]
  \centering
  \begin{minipage}[b]{0.48\textwidth}
    \centering
    \includegraphics[width=\linewidth]{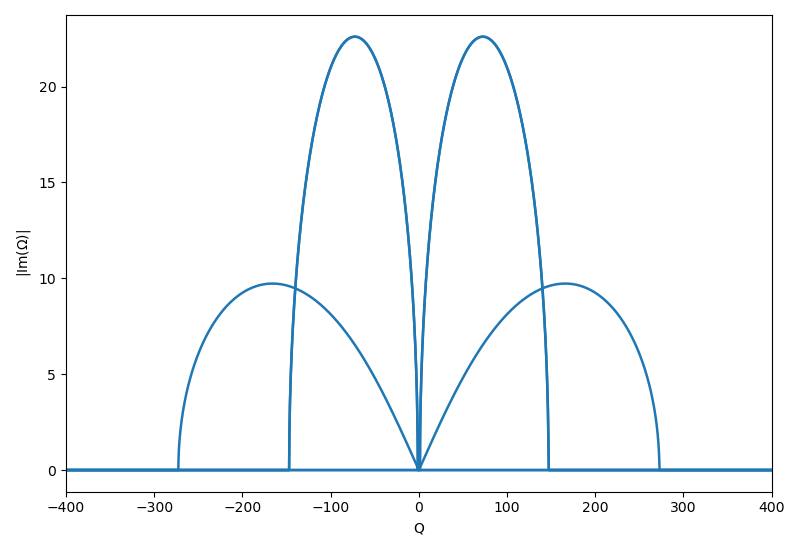}\\[-0.3\baselineskip]
    (a) $g_1=g_2=0$, $g_3=-1$
  \end{minipage}\hfill
  \begin{minipage}[b]{0.48\textwidth}
    \centering
    \includegraphics[width=\linewidth]{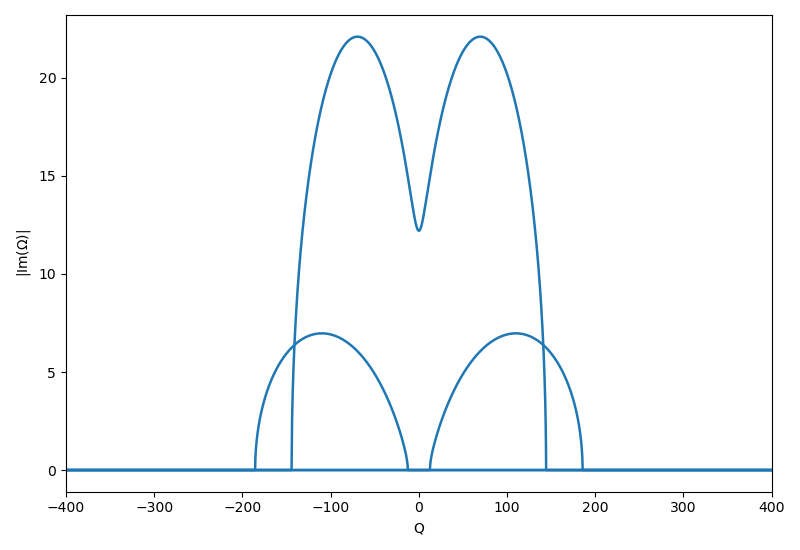}\\[-0.3\baselineskip]
    (b) $g_1=g_2=g_3=0$
  \end{minipage}

  \caption{Gain $|\mathrm{Im}(\Omega)|$ versus $Q$ for $a_1=18$, $a_2=10$, $c_1=0.2$, $c_2=0.8$, $g_1=g_2=0$, $s_1=s_2=1$ and $s_3=-1$.
  (a) With Kerr nonlinearity, $g_3=-1$: the condition
  $0<\mathcal{R}_{3WRI}\le-\mathcal{R}_g$ holds and there is  only two baseband instabilities.
  (b) Pure resonant triad, $g_3=0$: explosive instability occurs, besides one passband instability.}
  \label{fig1}
\end{figure*}

\begin{figure*}[!t]
  \centering
  \begin{minipage}[b]{0.48\textwidth}
    \centering
    \includegraphics[width=\linewidth]{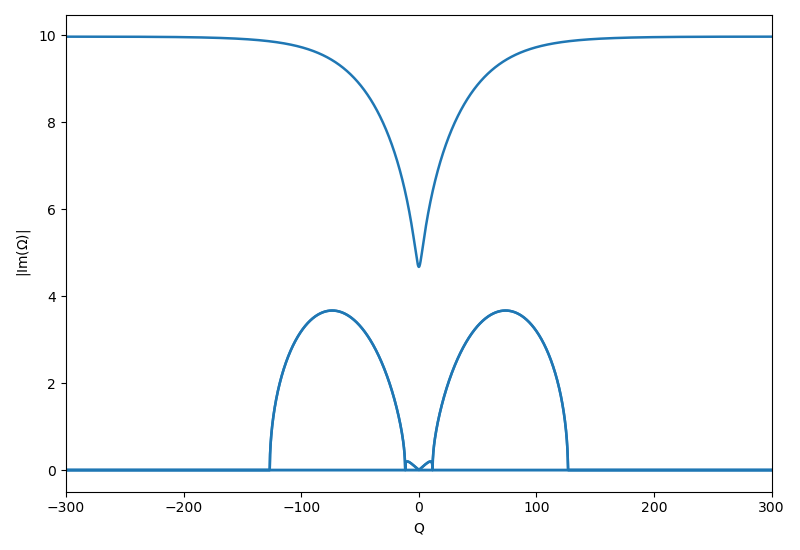}\\[-0.3\baselineskip]
    (a) $g_1=g_2=0$, $g_3=1.54$
  \end{minipage}\hfill
  \begin{minipage}[b]{0.48\textwidth}
    \centering
    \includegraphics[width=\linewidth]{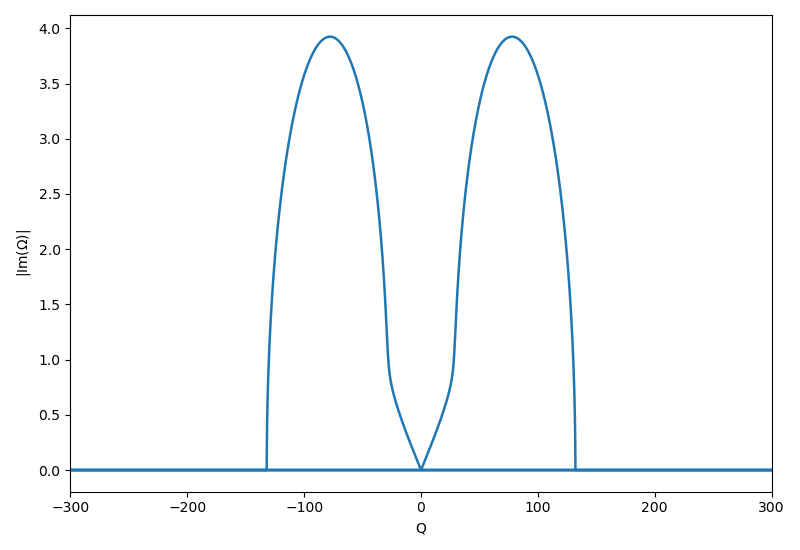}\\[-0.3\baselineskip]
    (b) $g_1=g_2=g_3=0$
  \end{minipage}

  \caption{Gain $|\mathrm{Im}(\Omega)|$ versus $Q$ for $a_1=19$, $a_2=12.6$,  $c_1=0.32$, $c_2=0.18$, $g_1=g_2=0$, $s_1=s_2=-1$, $s_3=1$.
  (a) With Kerr nonlinearity, $g_3=1.54$: the condition
  $0<-\mathcal{R}_{3WRI}<\mathcal{R}_g$ holds and there is an explosive instability with plateau, besides one baseband and one passband instabilities.
  (b) Pure resonant triad, $g_3=0$: there is only a baseband instability.}
  \label{fig2}
\end{figure*}

In the following, we derive conditions on the physical parameters and on the Kerr nonlinearities, in order to have transitions between explosive instability and MIs.\newline
Looking at Case C and Case D of Table \ref{tbl1}, we deduce that there are values of $g_j\ne0$ such that the solutions undergo linear stability, baseband, or passband MI, even if the physical parameters are chosen in the domain where $\mathcal{R}_{3WRI}>0$, that is, where explosive instability and finite-time \ blow-ups occur with no Kerr nonlinearity. Therefore, the gain function  computed at $Q=0$ with the addition of the Kerr effect suggests that the blow-up is linearly stabilized, or the explosive instability turns into a baseband or passband MI. In such a case, \eqref{cond0} reduces to the following more stringent condition
\begin{equation}\label{cond}
0<\mathcal{R}_{3WRI}\le -\mathcal{R}_{g}.
\end{equation}
For instance, Figure \ref{fig1} shows that only MIs occur  when $a_1=18$, $a_2=10$, $c_1=0.2$, $c_2=0.8$, $g_1=g_2=0$, $g_3=-1$, $s_1=s_2=1$, $s_3=-1$, and the condition \eqref{cond} is satisfied; instead, if we set $g_3=0$, explosive instability occurs.
However, we numerically observe that, under condition~\eqref{cond}, the explosive instability is suppressed and replaced by baseband or passband MIs only, which may extend to arbitrarily large wavenumbers when a gain plateau is present.\newline
Vise versa, Case 3 in Table \ref{tbl2} suggests that there are values of the Kerr coefficients $g_j$ such that solutions become explosively unstable even if the physical parameters are chosen in the domain where $\mathcal{R}_{3WRI}<0$, that is, where baseband or passband MI occurs with no Kerr nonlinearity. Thus, the Kerr effect transforms MI into explosive instability, and the condition \eqref{cond:2bis} reduces to 
\begin{equation}
0<-\mathcal{R}_{3WRI}<\mathcal{R}_g.
\end{equation}
For physical parameters $a_1=19$, $a_2=12.6$,  $c_1=0.32$, $c_2=0.18$, $g_1=g_2=0$, $g_3=1.54$, $s_1=s_2=-1$, $s_3=1$, not only does Kerr nonlinearity trigger explosive instability, but it also broadens it to values of $\abs{Q}$ that are arbitrarily large. Instead, if we also set $g_3=0$, then only MI occurs, in accordance with the findings in \cite{Romano2}; see Figure \ref{fig2}.

\section{Conclusions}\label{sec:4}
In summary, we have presented, among other results, unconventional mechanisms of linear instability. In a nondispersive system, the Kerr effect can suppress explosive instability and turn it into MI, or vise versa. Moreover, it can extend all three known types of instability (explosive, baseband, and passband), which are usually confined to a finite range of perturbation wavenumbers, to arbitrarily large wavenumbers. Finally, for suitable values of the Kerr coefficients, the system becomes linearly stable.\newline
Within the $3$WRI model with Kerr nonlinearity, the gain plateaus persist up to arbitrarily large wavenumbers. Higher-order effects neglected here, such as dispersion and dissipation, are expected to modify the gain at large wavenumbers. Whether and how they affect the plateaus, as well as the nonlinear stage of the instabilities discussed here, and in particular the dynamics associated with gain plateaus, will be the subject of future work.

\section*{Declaration of competing interest}
The author declares that there is no known competing financial interests or
personal relationships that could have appeared to influence the work
reported in this paper.

\subsection*{Acknowledgement}
This research work has been carried out under the auspices of the Italian GNFM (Gruppo Nazionale
Fisica Matematica), which is gratefully acknowledged.

\appendix
\section{Linearized equation}\label{app:lin}

When the plane-wave background $W$, given by \eqref{w:vec} with \eqref{plane}, is perturbed by the plane-wave perturbations $dW$ in \eqref{vec:bis}, the general linearized equation \eqref{lin} reduces to \eqref{lin2}. Indeed, for $j=1,2,3$, the $Hess[\mathcal{H}]$ has the second functional derivatives as its entries, namely,
\begin{equation}
\frac{\delta^2H}{\delta \bw_j^2}, \qquad
\frac{\delta^2H}{\delta w_j^2}, 
\end{equation}
along the diagonal, and 
\begin{equation}
\frac{\delta^2H}{\delta  w_j\delta\bw_j}, \qquad
\frac{\delta^2H}{\delta \bw_j \delta w_j}, 
\end{equation}
as off-diagonal entries. They consist of applying the first functional derivatives provided in \eqref{der1:a} and \eqref{der1:b} twice. Multiplying $Hess\left[\mathcal{H}\right]$ on the left by the symplectic matrix $\mathcal{J}$ given by \eqref{J}, after applying the $\mathcal{J}Hess\left[\mathcal{H}\right]+\partial_t(\cdot)$ to  $W\left(dW\mathbf{I}_{6\times 1}\right)$, we obtain 
\begin{equation}
i\Theta
=
\begin{pmatrix}
-Q\,C - E & D \\
-D & -Q\,C + E
\end{pmatrix},
\end{equation}
where
\begin{equation}
\begin{split}
&C = \mathrm{diag}(c_1, c_2, 0), \\&
E = \mathrm{diag}(a_2 a_3 c_2 s_1/a_1, a_1 a_3 c_1 s_2/a_2, 2),
\end{split}
\end{equation}
\begin{equation}
D =
\begin{pmatrix}
0 & a_3 c_2 s_1 & a_2 c_2 s_1 \\
a_3 c_1 s_2 & 0 & a_1 c_1 s_2 \\
a_2 (c_1 - c_2) s_3 & a_1 (c_1 - c_2) s_3 & 0
\end{pmatrix}.
\end{equation}
Finally, collecting all the terms multiplied by $e^{iQ x}$ and redefining the perturbation matrix as $B(t)$ in \eqref{B}, the linearized equation \eqref{lin} becomes the one in \eqref{lin2}.

\section{$\Omega\sim Q$ as $\abs{Q}\rightarrow\infty$}\label{sec:0}

We show that $\Omega\sim Q$ as $\abs{Q}\rightarrow\infty$ using the Newton polygon. We consider the dispersion relation
\begin{equation}
  P(\Omega;Q) = \sum_{n=0}^{6} k_n(Q)\,\Omega^n = 0 , \qquad k_6 = 1 ,
  \label{eq:disp}
\end{equation}
whose coefficients $k_n(Q)$ are polynomials in $Q$. The scaling of the roots
with $Q$ in the limits $|Q|\to\infty$
follows from the dominant-balance principle applied to \eqref{eq:disp}.
We look for roots behaving as $\Omega \sim Q^{p}$. If $k_n(Q)\sim Q^{e_n}$
in the limit under consideration, the term $k_n\Omega^n$ scales as
$Q^{e_n + np}$. A root can exist only if at least two terms balance for some $m\neq n$, that is,
\begin{equation}
\frac{e_m-e_n}{m-n}=-p,
\end{equation}
while all the other terms are
subdominant. The points $(n,e_n)$ in the plane are the endpoints of an edge of the Newton polygon. 
Each edge with slope $-p$ yields a group of
roots with $\Omega\sim Q^{p}$ and the horizontal length, i.e., $e_m-e_n$, of the edge equals
the number of roots in that group. 
Let $e_n$ denote the highest power of $Q$ appearing in $k_n(Q)$:
\begin{center}
\begin{tabular}{@{}lccccccc@{}}
\toprule
$n$   & 0 & 1 & 2 & 3 & 4 & 5 & 6 \\
\midrule
$e_n$ & 4 & 3 & 4 & 3 & 2 & 1 & 0 \\
\bottomrule
\end{tabular}
\end{center}
For $|Q|\to\infty$ the dominant terms are those with the highest exponent,
so the relevant boundary of the points $(n,E_n)$ consists of two main edges:
\begin{itemize}
  \item the edge from $(0,4)$ to $(2,4)$, of slope $0$, which gives two
        roots with $\Omega=O(1)$; since the point $(1,3)$ lies below the
        edge, only $k_0$ and $k_2$ contribute at leading order;
  \item the edge from $(2,4)$ to $(6,0)$, of slope $-1$, which gives four
        roots with $\Omega\sim Q$.
\end{itemize}

\begin{center}
\begin{tikzpicture}[scale=0.7]
  \begin{scope}[xshift=9cm]
    \draw[->] (-0.3,0) -- (6.6,0) node[right] {$n$};
    \draw[->] (0,-0.3) -- (0,4.6) node[above] {$E_n$};
    \foreach \x/\y in {0/4,1/3,2/4,3/3,4/2,5/1,6/0}
      \fill (\x,\y) circle (2.5pt);
    \draw[thick] (0,4) -- (2,4) -- (6,0);
    \node at (3,-1.1) {$|Q|\to\infty$};
  \end{scope}
\end{tikzpicture}
\end{center}

In the second case, $\Omega$ and $Q$ are of the same order, i.e., $\Omega=\lambda Q$
with $\lambda=O(1)$. Substituting this ansatz into the characteristic polynomial, we
obtain Eq.~\eqref{eq:leading} at the leading order $O(Q^6)$, whose roots are the three
double roots $\lambda_j=-c_j$, $j=1,2$, and $\lambda_0=0$; the latter corresponds to
the first case, i.e., $\Omega=O(1)$. Since all these roots are real, no instability
appears at this order, and the next order must be analyzed. To this end, we write $\Omega_j=-c_jQ+\epsilon_j$, for $j=1,2$, and $\Omega_0=\epsilon_0$,
where $\epsilon_j,\epsilon_0=o(Q)$. Since the roots $\lambda_j$ are double, the corrections
$\epsilon_j$ could a priori scale as $Q^{1/2}$. However, the invariance
$P(-\Omega,-Q)=P(\Omega,Q)$ rules out homogeneous terms of odd
degree in $(\Omega,Q)$; in particular, $P$ contains only terms of degree
$6$ and $4$, so that the balance occurs at order $Q^4$ with $\epsilon_0,\epsilon_j=O(1)$ and $\epsilon_j^2=\Delta_j$ and $\epsilon_0^2=\Delta_0$.

\end{document}